\documentclass[11pt]{article}
\makeatletter\def\input@path{{acl_draft/}}\makeatother
\usepackage[preprint]{acl}
\usepackage{times}
\usepackage{latexsym}
\usepackage[T1]{fontenc}
\usepackage[utf8]{inputenc}
\usepackage{microtype}
\usepackage{inconsolata}
\usepackage{graphicx}
\usepackage{booktabs}
\usepackage{multirow}
\usepackage{amsmath,amssymb}
\usepackage{xcolor}
\usepackage{xspace}
\usepackage{adjustbox}
\usepackage{float}
\newcommand{\tradeoff}{privacy-utility trade-off}

\newcommand{\partitle}[1]{\par\smallskip\noindent\textbf{#1.}\ }

\newcommand{\ours}{\textsc{TopicGate}\xspace}

\title{\text{TopicGate}: Data Minimization through Knowledge Delegation \\for Remote LLM Inference}

\author{Yuyang Xia\textsuperscript{1} \quad Ruixuan Liu\textsuperscript{1, 2}
  \quad Liang Zhao\textsuperscript{1} \quad Li Xiong\textsuperscript{1} \\
  \textsuperscript{1}Emory University \quad \textsuperscript{2}Yale University \\
  \texttt{\{yuyang.xia, liang.zhao, lxiong\}@emory.edu} \quad
  \texttt{ruixuan.liu@yale.edu}}

\begin{document}
\maketitle
\begin{abstract}

Remote large language models (LLMs) help users answer questions and make decisions given the local context, such as medical histories and internal business records. However, sending the context directly to a remote model exposes it to the remote provider. 
Recent data minimization works leverage a small on-device model to either abstract the record before sending it or request task-relevant knowledge from the remote model. In both cases, task-relevant information retained in outgoing messages may itself be identifying. We show through linkage attacks that such messages can often be linked to their source records even when conventional PII and quasi-identifier checks indicate almost no risk. 
To mitigate such information leakage, we propose topic-bottleneck delegation (\textsc{TopicGate}), which decouples topic selection from question generation. \textsc{TopicGate} trains a local selector to select a small set of task-relevant knowledge topics, and uses a separate writer to generate questions based on these topics without accessing the original records. We further introduce a privacy-aware training objective for the topic selector to explicitly balance task utility and record linkability.
Experimental results show that \textsc{TopicGate} achieves a more favorable privacy-utility trade-off than the record-editing and delegation baselines across all evaluated tasks.

\end{abstract}

\section{Introduction}
\label{sec:intro}

AI assistants increasingly rely on remote large language models (LLMs) to answer questions, make decisions, and perform tasks involving sensitive local context, such as medical histories and internal business records. However, sending this context to a remote model exposes it to the remote provider. Following the principle of data minimization, only information necessary for a task should leave the user's device. An emerging approach is to put a small, trusted model on the device, which has access to the full record and decides what to send to a stronger remote model~\citep{li2025papillon,narayan2025cost}.

\textbf{Record-editing methods} send a reduced version of the record to the remote model
by retaining task-relevant passages~\citep{huang2026need} or compressing
the text~\citep{pan2024llmlingua}. The remote model then answers the task based on the reduced record.
\textbf{Delegation methods} use a local model to formulate questions requesting task-relevant knowledge from the remote model and combine the remote response with the original record to produce
the final answer locally~\citep{li2025papillon,wang2026privmesa}.

For record-editing methods, removing explicit identifiers such as names
and dates may still leave a record identifiable by its particular details. These are often
the same details the task requires. For example, whether a patient is
pregnant along with underlying conditions and treatment history may collectively identify the patient while determining which treatment is appropriate. 

\begin{figure*}[t]
\centering
\includegraphics[width=1.1\textwidth]{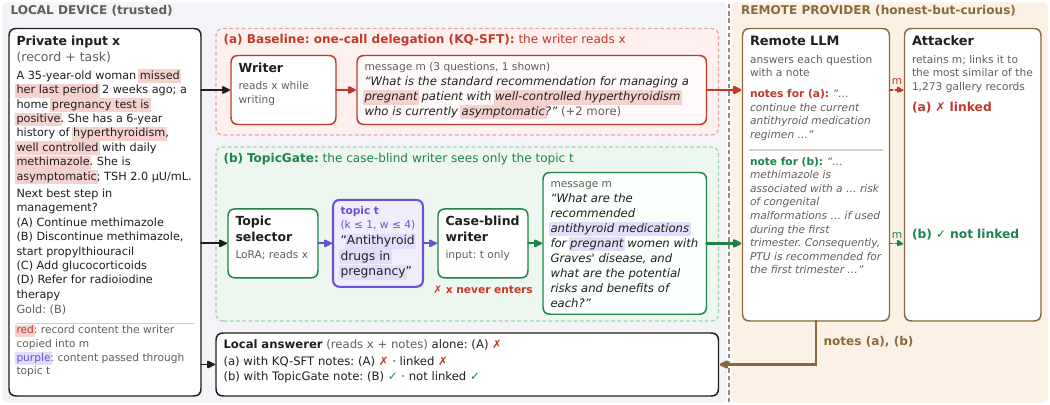}
\caption{\ours versus one-call delegation (KQ-SFT) on a MedQA test record (real outputs, $k{=}1,w{=}4$).}
\label{fig:method}
\end{figure*}

Delegation methods allow the local model to consult the remote model
about treatments without sending the clinical record. However, the local model
may still incorporate sensitive details from the record when formulating its request.
In Figure~\ref{fig:method}(a), the local model in the baseline pipeline asks how to manage
hyperthyroidism in a pregnant patient. It also mentions that the
condition is well controlled and the patient is asymptomatic. Although
the request takes the form of a general medical question, these additional
details help distinguish the case from others involving the same condition.

To measure this privacy risk, we
consider record linkability: the extent to which an outgoing message can be linked to its source record. We estimate it with a linkage attack where an attacker holds a set of candidate records and identifies the closest record to the outgoing message. While actual privacy risk depends on the attacker’s background knowledge and capabilities, the linkage rate provides an empirical proxy for information leakage beyond explicit identifiers. Unlike conventional personally identifiable information (PII) and quasi-identifier checks, this approach does not rely on predefined identifying attributes (Section~\ref{sec:results}).

We then propose \textbf{topic-bottleneck delegation} (\ours; Figure~\ref{fig:method}(b)) based on a simple design principle: the model generating the outgoing message should not have direct access to the sensitive record.
To realize this principle, \ours separates the roles of knowledge selection and question generation.
A local topic selector reads the record and outputs at most $k$ short task-relevant knowledge topics, each with at most $w$ words, such as ``antithyroid drugs in pregnancy''. A separate case-blind writer receives only these topics and turns each one into a question for the remote model. By design, all information in the outgoing message must pass this topic gate.
This has two practical benefits: 1) inspectability: the short topic list makes record-dependent information flow easier to inspect;
and 2) controllability: the topic budget $(k,w)$ controls how much information passes through without retraining. The local model then answers the original task using the record and the remote model's replies.

Our contributions are:
\begin{itemize}
  \item \textbf{Privacy risk characterization beyond explicit identifiers.}
        We assess privacy leakage beyond explicit identifiers through a linkage attack: an attacker holding a set of candidate records tries to link an outgoing message to its source record, and its success rate (the linkage rate) provides an empirical measure of record linkability. Our analysis of medical cases reveals privacy risks that PII and quasi-identifier checks miss. We also show that the sentences useful for the task are often the most identifying ones, highlighting a fundamental challenge for record-editing methods (Sections~\ref{sec:tension} and~\ref{sec:attackeval}, Appendix~\ref{app:qi}).

  \item \textbf{Topic-bottleneck delegation.}
        We propose \ours, which decouples topic selection (topic selector) from question generation (writer) and restricts record-dependent information flow through a short, human-readable topic list.
        This architecture improves inspectability and provides an adjustable topic budget for controlling the \tradeoff{} without retraining. We further introduce a privacy-aware training objective for the topic selector that explicitly balances task utility and record linkability (Section~\ref{sec:methodology}).

  \item \textbf{Comprehensive experiments.}
      Across MedQA, Medbullets, and phishing-email detection, \ours offers a better \tradeoff{} than
      deployable baselines, using a topic selector trained only on MedQA. Ablations show that the gain comes from hiding the record from the writer. Shorter messages or privacy-aware instructions alone do not achieve comparable privacy-utility trade-offs (Section~\ref{sec:results}).
\end{itemize}

\section{Related work}
\label{sec:related}

\paragraph{Local-remote delegation.}
A small local model can consult a stronger remote model by sending extracted
keywords~\citep{zhang2024enhancingsmallmedicallearners}, optimized
prompts~\citep{li2025papillon}, or knowledge requests from a trained clinical
agent~\citep{wang2026privmesa}. Related work learns multi-turn consultation
policies~\citep{zeng2026localfirstintelligenceproactiveslm}, rewrites prompts by
contextual privacy~\citep{ngong-etal-2025-protecting}, routes content between
models~\citep{hui2026privacy,narayan2025cost}, delegates agent
operations~\citep{yuan2026paac}, or hides the task
intent~\citep{wang2026ask}. Their privacy evaluations rely on explicit
PII~\citep{li2025papillon}, predefined
quasi-identifiers~\citep{li2026beyond,wang2026privmesa}, or annotated private
information~\citep{zeng2026localfirstintelligenceproactiveslm}.
\ours prevents the message-generating component from accessing the record and
measures disclosure by record linkability. Restricting what flows downstream is a
long-standing idea in representation learning~\citep{tishby2000ib} and has been
used against privacy attacks at the activation level~\citep{noorbakhsh2026defense};
\ours applies it at the natural-language interface, with a human-readable topic
list as the bottleneck.

\paragraph{Record editing and prompt sanitization.}
Record-editing methods keep task-relevant content under contextual
integrity~\citep{huang2026need,nissenbaum2004privacy} or compress
prompts~\citep{jiang2023llmlingua,pan2024llmlingua}. Search-based data
minimization~\citep{zhou2026operationalizing} needs remote evaluations of
candidate inputs and reference answers, neither of which is available at inference
time; all methods we evaluate act locally, with supervision from public training
data only. Differentially private sanitization~\citep{mattern2022limits} and
format-preserving encryption protect surface tokens but can retain linkable
semantics, and anonymizing prompts barely reduces their linkability to their
authors~\citep{pham2026can}.

\paragraph{Text linkability.}
Classical linkage attacks use quasi-identifiers and
$k$-anonymity~\citep{sweeney2002kanonymity}, and sparse records can be linked from
combinations of individually common attributes~\citep{narayanan2008robust}. LLMs
infer personal attributes from innocuous text~\citep{staab2024beyond}, retrieval
or classification attacks link sanitized documents to their
sources~\citep{morris2022unsupervised,manzanares2024evaluating}, PII scrubbing
leaves most MedQA patient information linkable~\citep{xin2026false}, and removing
PII from delegated prompts leaves most attribute leakage in
place~\citep{ren-teo-2026-mind}. We instead measure record identification with one
linkage attack across all minimization methods (Section~\ref{sec:methodology}).

\section{Methodology}
\label{sec:methodology}

\subsection{Setting and threat model}
\label{sec:collab}
Each instance has a private input $x=(r,o)$: a record $r$ (e.g., a clinical case; in our medical datasets, the vignette including its final question sentence) and task information $o$ (e.g., the answer options of a multiple-choice question). A local model $L$ reads $x$ and, under a message policy $M$, sends a message $m=M(x)$ to a remote model. 

We assume an honest-but-curious remote provider: it follows the requested task but may retain the outgoing message $m$ and attempt to identify its source record.
The attacker has access to a gallery $\mathcal{G}=\{r^{(1)},\ldots,r^{(N)}\}$ containing the complete
source record and $N-1$ other records from the same distribution.
Gallery entries contain the record text only, not the answer options.
This is a strong background-knowledge assumption:
the attacker already holds the full candidate records and only needs to determine which one produced the message.
We use this setting to test whether the outgoing message distinguishes its source from other similar records.

\subsection{Linkage attack and privacy metric}
\label{sec:linkage}
We evaluate whether an attacker can match an outgoing message
to its source record.
For a fixed gallery, let $J$ be the source index, sampled uniformly
from $\{1,\ldots,N\}$.
The policy generates $m=M(x^{(J)})$, and an attacker $A$ predicts
the source index as $\hat{J}=A(m,\mathcal{G})$.
We define the linkage rate as
\begin{equation}
    R_A(M)=\Pr[\hat{J}=J],
\end{equation}
where the probability is over the source index and any randomness
in the policy and attacker.
Random guessing achieves a linkage rate of $1/N$.
We compute the linkage rate on the record-derived part of $m$.
Record-editing methods send the answer options unchanged alongside the edited record.
We exclude these options from both the message and the gallery:
options differ across questions, so including them would make every such method trivially linkable.

The linkage rate measures how often an attacker can identify the source record from the outgoing message.
We use it as our empirical privacy metric and compare methods under the same gallery and attack settings.
It measures record identification rather than all forms of sensitive information disclosure: a message may reveal a sensitive attribute without identifying a unique record.

This evaluation does not require a predefined list of identifying
fields.
Instead, it tests whether the message contains enough information
to distinguish its source from the other candidate records.
It applies to both edited records and knowledge questions,
allowing us to evaluate these approaches under the same protocol.
The resulting linkage rate depends on the gallery, its size,
and the attacker used.

In comparison, PII audits check for explicit identifying information,
while schema-based quasi-identifier audits assess combinations
of selected fields~\citep{sweeney2002kanonymity,wang2026privmesa}.
Our linkage evaluation asks a different question:
can the message be matched to its source using the record
as a whole?

This distinction matters when identifying information is spread
across many details.
In clinical cases, combinations of symptoms, medical history,
and test results may distinguish a record even when explicit
identifiers are absent.
This is related to the identification risks observed in sparse, high-dimensional data~\citep{narayanan2008robust}.
In Section~\ref{sec:results} and
Appendix~\ref{app:qi}, our experiments compare the linkage attack with explicit-PII and quasi-identifier audits.

\subsection{Sentence-level utility and linkability}
\label{sec:tension}

A central challenge in data minimization is that task-relevant information may itself be identifying. To characterize this tension, we investigate the relationship between sentence-level utility and record linkability. 
For each of the 968 MedQA test questions with at most 10 sentences, we compute exact sentence-level
Shapley values~\citep{shapley1953value} to quantify each sentence's marginal contribution to task utility by evaluating all $2^n$
subsets of the $n$ record sentences.
The utility function is $v(S)=1$ if Qwen3.8-27B answers the question
correctly using sentences $S$, and $v(S)=0$ otherwise.
We then measure the linkage rate of each sentence when it is
sent alone.

\begin{table}[t]
\centering\small
\begin{adjustbox}{max width=\columnwidth}
\begin{tabular}{lrrr}
\toprule
Shapley value $\phi_i$ & Sentences & Avg. words & Linkage (\%) \\
\midrule
$\leq 0.05$       & 4{,}186 & 15.2 & 40.6 \\
$(0.05,0.15]$     &   799   & 14.5 & 43.4 \\
$(0.15,0.25]$     &   649   & 15.7 & 51.6 \\
$(0.25,0.35]$     &   347   & 16.6 & 64.8 \\
$(0.35,0.5]$      &   231   & 18.2 & 68.8 \\
$>0.5$            &   212   & 18.8 & 77.8 \\
\bottomrule
\end{tabular}
\end{adjustbox}
\caption{Single-sentence linkage rates on MedQA, grouped by
sentence-level Shapley value.}
\label{tab:tension}
\end{table}

As shown in Table~\ref{tab:tension}, sentences with higher
Shapley values have higher linkage rates, rising from 40.6\%
in the lowest group to 77.8\% in the highest.

This highlights a fundamental challenge for record-editing methods: retaining sentences with high utility also tends to increase record linkability.
Each of the high-value sentences alone is linked to its source
65-78\% of the time, and sending more sentences typically gives the attacker more
evidence. Even the least useful sentences are linked 40.6\% of the time on their
own, far above random guessing ($1/968\approx0.1\%$), so almost any retained
sentence carries identifying information.

Delegation methods~\citep{wang2026privmesa} offer an alternative in which the local model \(L\) formulates questions about general domain knowledge, consults the remote model, and integrates its responses with the original record to answer the task locally. Although instructed not to disclose patient-specific details, the local model has access to the record during question generation and may inadvertently restate parts of the case (e.g., “In a 45-year-old with episodic hypertension after cocaine use, ...”). As our ablation study shows (Section~\ref{sec:ablations}), privacy instructions alone are insufficient to address this limitation. 
\ours addresses this by separating information selection from question generation through a topic bottleneck.

\subsection{Topic-bottleneck delegation}
\label{sec:topicgate}

\partitle{Topic selection and question generation}
\label{sec:bottleneck}
\ours decouples topic selection from question generation through a constrained natural-language bottleneck. It uses two separate calls of the local model $L$:
$ t = L_\theta(x), \quad t=(t_1,\dots,t_{k'}),\ k'\le k,\ |t_j|\le w, $
and $ m = L(t).$
In the first call, $L_\theta$ ($L$ with a LoRA adapter $\theta$) acts as a
\emph{topic selector}: it identifies the knowledge needed for the task, as short topic phrases (a disease, drug, or mechanism). In the second call, $L$ acts as a
\emph{case-blind writer}: it receives only $t$ in its context, never $x$, and turns
each topic into one self-contained question. 
The topic budget $(k,w)$ is applied at inference time: we keep the first $k$ topics and shorten each to at most $w$ words without access to the record, so the same trained selector can accommodate different topic budgets at inference time without retraining (Appendix~\ref{app:capacity}).
The resulting topic list is then passed to the writer. The local model then integrates the remote responses with the original input to generate the final answer.

\paragraph{Example.}
Figure~\ref{fig:method} illustrates the process on a MedQA question about treating hyperthyroidism during pregnancy.
The local model initially gives an incorrect answer. 
The knowledge-query delegation baseline KQ-SFT generates knowledge questions but includes several details from the case, allowing the attacker to identify the source record.
In contrast, \ours selects the topic ``antithyroid drugs in pregnancy'' and generates a question from this topic alone.
In this example, the attacker fails to identify the source, while the remote response provides the knowledge needed for the local model to answer correctly.

\partitle{Training the topic selector}
\label{sec:training}
We train the topic selector on the public MedQA training split, using
a teacher LLM.
Because these
records are public, the teacher can access them in full.
For each training record, the teacher first generates  knowledge questions from the input as a one-call
questioner, and then rewrites each question as a short topic phrase.
We fine-tune the local model on the
resulting (record, topics) pairs with LoRA~\citep{hu2021lora}
(Appendix~\ref{app:selector_training}).
The writer is the base local model with a fixed prompt and is not
fine-tuned (Appendix~\ref{app:prompts}).

For comparison, \textsc{KQ-SFT} is trained on the teacher-generated questions themselves.
The two models therefore derive their supervision from the same knowledge questions but differ  in the training
target: KQ-SFT learns to write  questions directly from the record, whereas
\ours learns to select knowledge topics and leaves question generation to a separate writer without access to the record.

\paragraph{Privacy-aware training of the selector.}
\label{sec:dpo}
The supervised selector imitates the teacher's knowledge topics without explicitly optimizing privacy. To reward less
linkable choices directly, we further train it with direct preference optimization (DPO)~\citep{rafailov2023direct}
on MedQA. For each training
record, we sample several topic sets, run each through the deployed pipeline, and
score it as
\begin{equation}
  s = P_L(\text{gold}\mid x,\text{notes}) - \lambda / r,
  \label{eq:dpo}
\end{equation}
where $P_L$ is the local model's probability of the correct option and $r$ is the
rank of the source record among the training records under the linkage attack.
We set $1/r=0$ when no question is sent. The highest- and lowest-scoring topic sets form a
preference pair, and $\lambda=0$ gives a utility-only control. The writer is
unchanged, so the bottleneck still holds. Appendix~\ref{app:dpo} gives the training
details.

\partitle{Privacy implications}
Within the message generation pipeline, only the topic selector accesses the original input, so all record-dependent information passes through the topic list \(t\).
Since the writer is a fixed model with greedy decoding, question generation is a deterministic post-processing of the topic list \(t\) and cannot introduce additional record-dependent information, so an attacker cannot link $m$ to its source more often than it could link $t$. 
This also offers two practical benefits: 1) inspectability: all record information that leaves the device is contained in a short, human-readable topic list of at most $k\cdot w$ words, which a deployer can inspect; and 2) controllability: the adjustable topic budget \((k,w)\) provides a direct mechanism for controlling the information bottleneck.
However, these properties do not guarantee low record linkability: the topics themselves can still identify the record, and how often they do depends on the trained selector. We therefore measure the linkage rate of \ours empirically (Section~\ref{sec:results}).

\section{Experimental setup}
\label{sec:experiments}

\subsection{Models and datasets}
\label{sec:data}
Our main experiments use \textbf{Llama-3-8B-Instruct}~\citep{grattafiori2024llama3} as the local model and
\textbf{Qwen3.8-27B}~\citep{qwen38_27b,qwen38} as the remote model. Both models use greedy decoding. Qwen3.8-27B also serves as the teacher for training the topic selector. 
To evaluate generalizability across models, we keep the selector and writer fixed
and vary the remote model that answers the knowledge questions and the local
model that generates the final task answers (Section~\ref{sec:modelswap}).

We use three datasets.
\textbf{MedQA-USMLE}~\citep{jin2021medqa} contains four-option questions built on
clinical vignettes. The record is the vignette, including its final question sentence, and the four options are task information. 
All trained components use official training questions
(Appendix~\ref{app:selector_training}); we evaluate on all 1{,}273 official test
questions.
\textbf{Medbullets}~\citep{chen2025medbullets} contains 308 USMLE vignettes with the same record format as MedQA. We use it only for evaluation and apply the components trained on MedQA
without any additional training on Medbullets data.
\textbf{PhishFuzzer}~\citep{toth2025phishfuzzer} evaluates cross-domain generalization beyond medical question answering. Each
record is an e-mail (sender, subject, and body), and the task is to label it as
phishing or legitimate, with no answer options. We sample 1{,}000 e-mails (500 per class) for evaluation
and apply the MedQA-trained components without in-domain
training.

For each dataset, the linkage gallery contains its test records (1{,}273, 308, and
1{,}000 records).

\subsection{Baselines and reference settings}
\label{sec:baselines}
We compare \ours with two groups of baselines.
All methods use the same local and remote models and greedy decoding; for each baseline we use the authors' released prompts or code where
available and otherwise follow their description (Appendix~\ref{app:baselines}). Each method's table rows are chosen by its own budget, independently of the results:
Tables~\ref{tab:main}, \ref{tab:medbullets}, and~\ref{tab:phish} show the
smallest and largest budgets of NtK and keyword-based delegation, and \ours
at $(k,w)=(1,2)$, the default $(1,4)$, and $(3,8)$. For Shapley extraction we
show two thresholds, and LLMLingua-2 targets the corresponding Shapley output
lengths. Appendix~\ref{app:sweeps} lists all evaluated settings and shows the
trade-off curves.

\paragraph{Record-editing methods.}
These methods edit the record locally before sending it to the remote model.
\textbf{Shapley extraction} trains a local selector to predict which sentences to retain, using binary labels obtained by
thresholding exact sentence-level Shapley values at 0.15 (loose) or 0.25 (tight) (Appendix~\ref{app:shapley}).
\textbf{LLMLingua-2}~\citep{pan2024llmlingua} compresses the record to a word budget.
\textbf{Need-to-Know (NtK)}~\citep{huang2026need} retains task-relevant information within a word limit.
\textbf{Contextual-privacy rewriting}~\citep{ngong-etal-2025-protecting}
removes task-irrelevant sensitive content.

\paragraph{Delegation methods.}
The local model requests remote assistance and uses the response
with the original record to answer the task.
\textbf{PAPILLON}~\citep{li2025papillon} writes a privacy-conscious request and
aggregates the response locally.
\textbf{KQ-SFT} learns to generate teacher-produced knowledge questions
directly from the same inputs used to train our topic selector.
\textbf{Keyword-based delegation}~\citep{zhang2024enhancingsmallmedicallearners} sends keyphrases extracted from the record, with the answer options, and receives general
and option-specific context from the remote model.
\textbf{Generalized case} delegation~\citep{wang2026privmesa} describes clinical
findings in general terms; \textbf{+ DPO} adds PrivMeSA-style preference training.

\paragraph{Reference settings.}
We report local-only inference, which sends no message and, like any empty
message, is linked at chance ($1/N$); the full record, with a linkage rate of
100\%; and an oracle questioner in which the remote model writes questions from the
full record, a diagnostic rather than a deployable setting.

\paragraph{Our method.}
We use $(k,w)=(1,4)$ by default. On MedQA, we vary the number of topics
$k\in\{1,2,3\}$ and the word limit per topic $w\in\{2,4,8\}$ at inference
time with the same trained selector (Table~\ref{tab:capacity}).

\subsection{Metrics and linkage attacks}
\label{sec:metrics}

We report task accuracy and top-1 linkage rate (Section~\ref{sec:linkage})
as percentages. Higher accuracy and lower linkage rates are preferable.
All tables report a single run (seed 0). Appendix~\ref{app:seeds} gives mean and
standard deviation over three training seeds.
For record-editing methods, accuracy is measured on the remote
model's answer.
For delegation methods, accuracy is measured on the local
model's final answer.
For keyword-based delegation, the linkage rate is computed only on the transmitted keyphrases.

Our default attacker encodes the message and each gallery record
using BGE-large-en-v1.5~\citep{xiao2024c}, then selects the record
with the highest cosine similarity.
We refer to it as the BGE attacker.
It uses the same pretrained encoder for all methods and requires
neither identifying-field annotations nor method-specific training.  We also use the BGE attacker to compute the reciprocal-rank penalty for privacy-aware training (Section \ref{sec:topicgate}).

On MedQA, we also evaluate three alternative attackers: E5~\citep{wang2022e5}, BM25~\citep{robertson2009bm25}, and a retrieval-augmented
generation (RAG) attacker that reranks E5's top ten candidates using
Qwen (Appendix~\ref{app:attackers}). We report the linkage rate under the BGE attacker unless otherwise stated.

\section{Results}
\label{sec:results}

\begin{table}[t]
\centering\small
\setlength{\tabcolsep}{4pt}
\begin{adjustbox}{max width=\columnwidth}
\begin{tabular}{llrrr}
\toprule
& Method & Acc. & Linkage & Words \\
\midrule
\multirow{3}{*}{Ref.} & Local only & 59.4 & 0.1 & 0 \\
 & Full record & 79.7 & 100 & 119.6 \\
 & Oracle questioner & 78.3 & 58.5 & 59.3 \\
\midrule
\multirow{7}{*}{\rotatebox{90}{Editing}}
 & Shapley extraction (tight) & 49.8 & 37.6 & 14.1 \\
 & Shapley extraction (loose) & 64.0 & 76.2 & 41.4 \\
 & LLMLingua-2 (tight) & 49.8 & 42.6 & 15.2 \\
 & LLMLingua-2 (loose) & 64.4 & 81.1 & 45.9 \\
 & NtK, 7 words & 58.0 & 72.3 & 6.3 \\
 & NtK, 20 words & 67.8 & 96.4 & 20.0 \\
 & Contextual-privacy rewriting & 63.9 & 93.0 & 31.8 \\
\midrule
\multirow{6}{*}{\rotatebox{90}{Delegation}}
 & KQ-SFT & 70.3 & 58.4 & 59.9 \\
 & PAPILLON & 77.4 & 97.9 & 132.5 \\
 & Generalized case & 65.4 & 76.7 & 57.3 \\
 & Generalized case + DPO & 67.5 & 72.1 & 44.7 \\
 & Keywords, top-1 & 54.5 & 55.8 & 2.8 \\
 & Keywords, top-20 & 65.0 & 96.9 & 50.1 \\
\midrule
\multirow{3}{*}{\rotatebox{90}{Ours}}
 & \ours ($k{=}1,w{=}2$) & 63.9 & 18.0 & 19.8 \\
 & \ours ($k{=}1,w{=}4$) & 66.3 & \textbf{28.7} & 21.8 \\
 & \ours ($k{=}3,w{=}8$) & 69.1 & 36.8 & 69.3 \\
\bottomrule
\end{tabular}
\end{adjustbox}
\caption{MedQA accuracy and BGE linkage (\%). \emph{Words}: mean message length.
Keywords: keyword-based delegation~\citep{zhang2024enhancingsmallmedicallearners}.}
\label{tab:main}
\end{table}

\begin{table}[t]
\centering\small
\begin{adjustbox}{max width=\columnwidth}
\begin{tabular}{lccc}
\toprule
& $w=2$ & $w=4$ & $w=8$ \\
\midrule
$k=1$ & 63.9 / 18.0 & 66.3 / 28.7 & 67.2 / 32.4 \\
$k=2$ & 63.4 / 20.8 & 67.5 / 32.3 & 68.1 / 35.0 \\
$k=3$ & 62.5 / 22.9 & 66.9 / 33.7 & 69.1 / 36.8 \\
\bottomrule
\end{tabular}
\end{adjustbox}
\caption{Topic-budget sweep on MedQA: accuracy/linkage rate (\%). $k$: max topics;
$w$: max words per topic.}
\label{tab:capacity}
\end{table}

\subsection{Main results}
\label{sec:main}
Table~\ref{tab:main} compares the methods on MedQA.
Remote assistance provides substantial potential for improving task accuracy, as evidenced by the gap between local-only and full-record inference. \ours achieves substantially lower linkage rates than record-editing and delegation baselines while maintaining competitive task accuracy. 
Even at the smallest topic budget in the table, the
local model benefits from the remote replies.

\paragraph{Record-editing methods.}
Tight Shapley extraction
comes closest to the linkage rates of \ours among the record-editing
settings in Table~\ref{tab:main}, but its accuracy falls below local
inference. Its low linkage rate comes largely from sending nothing: it keeps no
sentence for 55.1\% of the records, whereas \ours sends a non-empty request
for every record. LLMLingua-2 at the loose setting reaches about the same
accuracy as default \ours, though its compressed records are much
easier to link. NtK with 20 words exceeds the accuracy of default \ours
(67.8\% vs.\ 66.3\%) but links 96.4\% of its requests; other record-editing
settings with higher accuracy are similarly linkable (Appendix~\ref{app:sweeps}).

\paragraph{Delegation methods.} Among the delegation baselines, relative to KQ-SFT, \ours incurs a modest loss in accuracy but cuts the linkage rate roughly in half. Replacing the KQ-SFT questioner with the oracle questioner improves accuracy but changes the linkage rate little, suggesting that greater model capability alone does not mitigate linkage risks. PAPILLON nearly matches the accuracy of the full record, but the attacker identifies the source
of almost every request. 
Generalizing clinical findings leaves many requests linkable, even after
preference training.
Keyword-based delegation is linkable even with a single keyphrase
(55.8\%) and reaches 96.9\% with the full candidate pool. Its accuracy
rises from 54.5\% to 65.0\% and stays below local inference with one keyphrase. Default \ours is more
accurate and less linkable than both keyword settings.

\paragraph{Topic budget.}
On MedQA, the word limit per topic has a larger effect on the linkage rate than the number of topics (Table~\ref{tab:capacity}). Allowing more
topics does not always improve accuracy. At the shortest word limit,
adding topics increases the linkage rate while accuracy declines.

\begin{table}[t]
\centering\small
\begin{adjustbox}{max width=\columnwidth}
\begin{tabular}{llrr}
\toprule
& Method & Acc. & Linkage \\
\midrule
\multirow{3}{*}{Ref.} & Local only & 46.4 & 0.3 \\
 & Full record & 63.6 & 100 \\
 & Oracle questioner & 66.9 & 64.6\\
\midrule
\multirow{7}{*}{\rotatebox{90}{Editing}}
 & Shapley extraction (tight) & 36.7 & 24.0 \\
 & Shapley extraction (loose) & 52.9 & 73.1 \\
 & LLMLingua-2 (tight) & 32.5 & 32.1 \\
 & LLMLingua-2 (loose) & 53.9 & 79.2 \\
 & NtK, 7 words & 40.9 & 78.6 \\
 & NtK, 20 words & 54.5 & 97.1 \\
 & Contextual-privacy rewriting & 47.7 & 95.8 \\
\midrule
\multirow{4}{*}{\rotatebox{90}{Delegation}}
 & KQ-SFT & 54.2 & 64.0 \\
 & PAPILLON & 67.2 & 98.4 \\
 & Keywords, top-1 & 35.7 & 62.7 \\
 & Keywords, top-20 & 44.5 & 97.4 \\
\midrule
\multirow{3}{*}{\rotatebox{90}{Ours}}
 & \ours ($k{=}1,w{=}2$) & 50.0 & 24.0 \\
 & \ours ($k{=}1,w{=}4$) & 55.5 & \textbf{34.4} \\
 & \ours ($k{=}3,w{=}8$) & 54.9 & 45.5 \\
\bottomrule
\end{tabular}
\end{adjustbox}
\caption{Medbullets accuracy and linkage (\%). All trained components transfer from MedQA.}
\label{tab:medbullets}
\end{table}

\begin{table}[t]
\centering\small
\begin{adjustbox}{max width=\columnwidth}
\begin{tabular}{llrr}
\toprule
& Method & Acc. & Linkage \\
\midrule
\multirow{3}{*}{Ref.} & Local only & 84.1 & 0.1 \\
 & Full record & 97.4 & 100 \\
 & Oracle questioner & 94.0 & 11.8\\
\midrule
\multirow{7}{*}{\rotatebox{90}{Editing}}
 & Shapley extraction (tight) & 48.7 & 5.2 \\
 & Shapley extraction (loose) & 51.0 & 9.1 \\
 & LLMLingua-2 (tight) & 52.4 & 5.2 \\
 & LLMLingua-2 (loose) & 54.1 & 9.0 \\
 & NtK, 20 words & 86.4 & 70.3 \\
 & NtK, 80 words & 93.6 & 92.6 \\
 & Contextual-privacy rewriting & 68.4 & 28.4 \\
\midrule
\multirow{4}{*}{\rotatebox{90}{Delegation}}
 & KQ-SFT & 93.0 & 9.6 \\
 & PAPILLON & 80.5 & 7.3 \\
 & Keywords, top-1 & 92.0 & 49.9 \\
 & Keywords, top-20 & 79.1 & 83.6 \\
\midrule
\multirow{3}{*}{\rotatebox{90}{Ours}}
 & \ours ($k{=}1,w{=}2$) & 91.8 & 2.6 \\
 & \ours ($k{=}1,w{=}4$) & 93.5 & \textbf{5.2} \\
 & \ours ($k{=}3,w{=}8$) & 92.9 & 14.5 \\
\bottomrule
\end{tabular}
\end{adjustbox}
\caption{PhishFuzzer accuracy and linkage (\%). All trained components transfer from MedQA.}
\label{tab:phish}
\end{table}

\subsection{Transfer to other datasets}
\label{sec:transfer}
Tables~\ref{tab:medbullets} and~\ref{tab:phish} report results on
Medbullets and PhishFuzzer with all trained components transferred
from MedQA. Appendix~\ref{app:sweeps} shows additional settings.

On Medbullets, \ours and KQ-SFT achieve similar accuracy, but the
linkage rate is lower for \ours. As on MedQA,
PAPILLON achieves higher accuracy at the cost of exposing enough
detail to link almost every request. On PhishFuzzer, requests from both KQ-SFT and \ours are harder to link than on the medical datasets under the respective test galleries.
Both improve over local inference with the default answerer. In contrast, the Shapley selector trained on clinical vignettes performs near chance on e-mails, and so does LLMLingua-2 matched to its short outputs. NtK with the largest word budget reaches similar accuracy to \ours, but most of its messages remain linkable.
Keyword-based delegation falls below local inference on Medbullets at both
budgets. On PhishFuzzer, a single keyphrase reaches 92.0\% accuracy but
links 49.9\% of the e-mails.

\subsection{How does writer access affect record linkability?}
\label{sec:ablations}

\begin{table}[t]
\centering\small
\begin{adjustbox}{max width=\columnwidth}
\begin{tabular}{llrrr}
\toprule
Topics & Writer & Acc. & Linkage & Words \\
\midrule
None (KQ-SFT) & sees case & 70.3 & 58.4 & 59.9 \\
\midrule
\multirow{2}{*}{Oracle} & sees case & 69.3 & 45.9 & 55.3 \\
 & \textbf{blind} & 69.5 & 39.4 & 70.0 \\
\midrule
\multirow{2}{*}{Zero-shot} & sees case, one call & 63.0 & 51.2 & 30.5 \\
 & \textbf{blind}, two stages & 64.1 & 37.6 & 36.9 \\
\midrule
\multirow{2}{*}{Trained selector} & sees case & 68.3 & 43.0 & 54.1 \\
 & \textbf{blind} (= \ours) & 69.1 & 36.8 & 69.3 \\
\bottomrule
\end{tabular}
\end{adjustbox}
\caption{MedQA writer ablations. Topic-based variants use $k=3$ and $w=8$. \emph{Words} is the mean message length.}
\label{tab:ablation}
\end{table}

Table~\ref{tab:ablation} separates the effect of writer access from the
choice of topics. We use a larger budget than the default to allow up to
three questions, as in KQ-SFT.

\paragraph{Fixed topics.}
We give two writers the same topics from the trained selector and allow only one to read the record. The writer without record access (blind) produces fewer linkable questions with little change in accuracy. We repeat
the comparison with oracle topics extracted by Qwen from KQ-SFT's
questions and observe the same pattern. In both comparisons the case-blind writer uses more words on average. Shorter messages
therefore cannot explain the reduction in the linkage rate.

\paragraph{Instructions alone.}
We also evaluate two variants without a trained selector.
In the first, the local model lists topics and writes a question for each
in a single call, under the same instruction to exclude case details.
Its linkage rate remains high (51.2\% vs.\ 36.8\% for \textsc{TopicGate}),
so the instruction alone does not keep record details out of the questions.
In the second, the untuned local model selects topics and a case-blind
writer turns them into questions in a separate call.
Its linkage rate is close to that of \textsc{TopicGate} (37.6\% vs.\ 36.8\%),
but its accuracy is much lower (64.1\% vs.\ 69.1\%).

These results highlight the importance of restricting record access during question generation while retaining a trained topic selector to preserve task utility.

\subsection{Privacy-aware training of the selector}
\label{sec:dpo_results}
Table~\ref{tab:dpo} evaluates the effect of privacy-aware training on the topic selector. The utility-only control ($\lambda=0$) changes the MedQA linkage rate marginally. Adding the privacy term reduces the linkage rate further at a small cost in accuracy. The reduction also carries over to Medbullets
and PhishFuzzer. 
Across three training seeds, incorporating the privacy penalty consistently reduces the mean linkage rate relative to utility-only DPO on all three datasets.

\begin{table}[t]
\centering\small
\begin{adjustbox}{max width=\columnwidth}
\begin{tabular}{lrrrrrr}
\toprule
& \multicolumn{2}{c}{MedQA} & \multicolumn{2}{c}{Medbullets} & \multicolumn{2}{c}{PhishFuzzer} \\
\cmidrule(lr){2-3}\cmidrule(lr){4-5}\cmidrule(lr){6-7}
Selector & Acc. & Linkage & Acc. & Linkage & Acc. & Linkage \\
\midrule
SFT & 66.3 & 28.7 & 55.5 & 34.4 & 93.5 & 5.2 \\
DPO, $\lambda=0$ & 66.7 & 27.7 & 57.5 & 33.4 & 93.0 & 3.6 \\
DPO, $\lambda=0.5$ & 65.8 & 25.0 & 57.8 & \textbf{26.3} & 93.7 & 2.7 \\
DPO, $\lambda=1$ & 65.2 & 24.2 & 59.1 & 26.6 & 93.7 & 2.7 \\
DPO, $\lambda=2$ & 65.0 & \textbf{23.5} & 55.2 & 26.9 & 94.2 & \textbf{2.5} \\
\bottomrule
\end{tabular}
\end{adjustbox}
\caption{Privacy-aware DPO for the topic selector ($k{=}1,w{=}4$), trained on
MedQA only. 
}
\label{tab:dpo}
\end{table}

\subsection{Sensitivity to the linkage attacker}
\label{sec:attackeval}
\begin{table}[t]
\centering\small
\begin{adjustbox}{max width=\columnwidth}
\begin{tabular}{lrrrr}
\toprule
Method & BGE & E5 & BM25 & RAG \\
\midrule
Full record & 100 & 100 & 100 & 100 \\
Shapley extraction (tight) & 37.6 & 38.2 & 43.2 & 42.3 \\
Shapley extraction (loose) & 76.2 & 77.4 & 81.5 & 81.1 \\
LLMLingua-2 (tight) & 42.6 & 44.1 & 44.5 & 44.2 \\
LLMLingua-2 (loose) & 81.1 & 82.2 & 82.6 & 82.3 \\
NtK, 7 words & 72.3 & 80.0 & 80.0 & 94.8 \\
PAPILLON & 97.9 & 97.8 & 98.4 & 99.1 \\
KQ-SFT & 58.4 & 50.3 & 38.7 & 73.5 \\
Generalized case & 76.7 & 72.3 & 65.1 & 89.2 \\
Keywords, top-20 & 96.9 & 96.5 & 99.9 & 99.4 \\
\ours ($k{=}3,w{=}8$) & 36.8 & 27.9 & 10.8 & 49.3 \\
\ours ($k{=}1,w{=}4$) & 28.7 & 20.3 & 8.7 & 39.7 \\
\quad + DPO, $\lambda{=}0$ ($k{=}1,w{=}4$) & 27.7 & 19.6 & 7.6 & 39.5 \\
\quad + DPO, $\lambda{=}0.5$ & 25.0 & 16.3 & 6.8 & 34.8 \\
\quad + DPO, $\lambda{=}1$ & 24.2 & 15.3 & 6.2 & 34.8 \\
\quad + DPO, $\lambda{=}2$ & 23.5 & 14.9 & 6.4 & 33.5 \\
\ours ($k{=}1,w{=}2$) & 18.0 & 11.5 & 5.2 & 24.3 \\
Oracle questioner & 58.5 & 51.1 & 39.9 & 74.7 \\
\bottomrule
\end{tabular}
\end{adjustbox}
\caption{Linkage rate (\%) under four attackers (MedQA, $|\mathcal{G}|=1{,}273$).}
\label{tab:attackers}
\end{table}

Table~\ref{tab:attackers} compares four attacks on the same MedQA
messages. BM25 and the RAG attacker perform similarly on Shapley
extraction and LLMLingua-2, both of which retain words from the record.
The distinction matters more for delegation methods, where generated questions may convey task-relevant information without sharing vocabulary with the corresponding records. For example, a question may refer to
a treatment without using the words that describe the patient's symptoms.
The RAG attacker
gives the highest linkage rate for every question-based delegation method in the table.
Keyword-based delegation sends words taken from the record, so BM25 links
almost every request.
Nevertheless, default \ours consistently achieves lower linkage rates than KQ-SFT across all four attackers. 

The choice of identifying fields also matters. The fixed-schema
attack rarely links generalized-case requests, yet BGE matches most
of them (Appendix~\ref{app:qi}). A request
can omit age and vital signs while retaining a distinctive combination
of clinical findings.

\subsection{Generalization across model configurations}
\label{sec:modelswap}

\begin{table}[t]
\centering\small
\begin{adjustbox}{max width=\columnwidth}
\begin{tabular}{lrrr}
\toprule
Remote model & Llama-3-8B & Llama-3.1-8B & Qwen3.5-9B \\
\midrule
\multicolumn{4}{l}{\textit{MedQA}} \\
None (local only) & 59.4 & 62.3 & 70.1 \\
Qwen3.8-27B & 66.3 & 68.1 & 77.9 \\
DeepSeek-V4.1-Flash & 67.5 & 69.1 & 78.6 \\
Kimi-K3.1-Pro & 67.6 & 69.1 & 78.0 \\
GLM-5.3 & 66.5 & 69.0 & 77.6 \\
\midrule
\multicolumn{4}{l}{\textit{Medbullets}} \\
None (local only) & 46.4 & 45.5 & 47.7 \\
Qwen3.8-27B & 55.5 & 56.2 & 64.6 \\
DeepSeek-V4.1-Flash & 55.8 & 54.5 & 62.3 \\
Kimi-K3.1-Pro & 57.1 & 54.9 & 61.7 \\
GLM-5.3 & 55.8 & 55.8 & 61.7 \\
\midrule
\multicolumn{4}{l}{\textit{PhishFuzzer}} \\
None (local only) & 84.1 & 92.8 & 93.4 \\
Qwen3.8-27B & 93.5 & 94.0 & 96.1 \\
DeepSeek-V4.1-Flash & 92.4 & 92.2 & 95.9 \\
Kimi-K3.1-Pro & 93.5 & 93.6 & 96.2 \\
GLM-5.3 & 92.6 & 93.6 & 96.1 \\
\bottomrule
\end{tabular}
\end{adjustbox}
\caption{Accuracy (\%) with the same \ours questions across model
combinations. Columns: local answerer.}
\label{tab:modelswap}
\end{table}

Qwen3.8-27B serves both as the teacher for the topic selector and as
the remote model in our main experiments. Do the questions still help
when a different remote model answers them? We report results for three local answerers in the 8B-9B range.
We reuse the questions generated
by the Llama-3-8B selector trained by supervised fine-tuning and the  writer at the
default budget. For each remote model, we give the same
replies to each local answerer along with the original record. No component is retrained. Since the attacker
observes only the questions, the linkage rate is fixed by design.
Appendix~\ref{app:modelswap} gives the model versions.

\paragraph{Medical question answering.}
On both medical datasets, all three local answerers benefit from the remote model across different model configurations  (Table~\ref{tab:modelswap}).
The choice of remote model makes a smaller difference than the choice of local answerer on these tasks. 
The best remote model also depends on the answerer. 

\paragraph{Phishing detection.}
Responses from every evaluated remote model improve
Llama-3-8B and Qwen3.5-9B's accuracy. The effect is mixed for Llama-3.1-8B.

\section{Conclusion}
\label{sec:conclusion}
We presented \ours, a privacy-aware delegation framework that decouples topic selection from question generation, and introduced a unified record linkage evaluation to assess privacy risks beyond explicit identifiers. Our experiments show that it achieves a more favorable \tradeoff{} than the evaluated record-editing and delegation methods.
The human-readable topic bottleneck also provides an interface for inspecting, editing, or approving selected topics before anything leaves the device.
A promising direction for future work is to cache remote responses by topic and reuse them across records, in the spirit of PrivMeSA’s lesson memory. Such reuse could further reduce the number of outgoing requests when different records require similar knowledge.

\section*{Limitations}
Our tasks are multiple-choice QA and binary classification, where correctness is easy to measure. 
The linkage rate measures identity leakage, not the disclosure of sensitive attributes. 
The structural guarantee bounds leakage by the topics but does not make the topics safe: rare-disease topics can still be identifying. 
We report results over three training seeds for the main trained components. However, our experiments use a single training domain, and the generalizability of the learned topic selector to more diverse domains remains an open question.

\section*{Ethics Statement}
All datasets are public exam-style questions without real patients, or public
research e-mail corpora. The
linkage attack uses standard retrievers and is used only to
measure risk. All datasets are used under their released research licenses, and no
new personal data was collected.

\bibliography{acl_draft/references}

\appendix
\raggedbottom
\renewcommand{\dbltopfraction}{0.95}\renewcommand{\dblfloatpagefraction}{0.5}\setcounter{dbltopnumber}{5}
\makeatletter\setlength{\@fptop}{0pt}\setlength{\@fpsep}{14pt}\setlength{\@fpbot}{0pt plus 1fil}\setlength{\@dblfptop}{0pt}\setlength{\@dblfpsep}{14pt}\setlength{\@dblfpbot}{0pt plus 1fil}\makeatother
\section{Prompts}
\label{app:prompts}
We list the MedQA prompts. The other datasets use the same templates, with the
domain words replaced for PhishFuzzer (e-mail security). The selector and writer use Llama-3-8B-Instruct throughout.
Section~\ref{sec:modelswap} varies the final local answerer.

\paragraph{Topic selector (zero-shot prompt; also the input format for SFT).}
\begin{quote}\small\ttfamily
You are a medical assistant running privately on the user's device. You must
answer the multiple-choice question below yourself, but first you may consult
an external expert. Decide which medical knowledge you lack or are unsure
about, and list up to 3 core medical topics to look up (a disease, drug,
mechanism, test, term or concept), each in at most 8 words. A topic names
general medical knowledge only: no patient details (age, sex, timeline,
history, exact values) and no combination of the case's findings. If you are
already confident in the answer, output only NONE. Output format: one topic
per line, prefixed T1:, T2:, T3:, and nothing else.
\end{quote}

\paragraph{Case-blind writer.} The user message contains only the topic list.
\begin{quote}\small\ttfamily
You write questions for an external medical expert on behalf of a clinician.
You are given only a list of medical topics. Write exactly one short,
self-contained question per topic, in the same order, asking for the general
medical knowledge about that topic that would help answer a clinical
multiple-choice question (key features, mechanism, criteria or how it differs
from related conditions). Output format: one question per line, prefixed Q1:,
Q2:, Q3:, and nothing else.
\end{quote}

\paragraph{Topic budget.}
\label{app:capacity}
The selector is trained once, on teacher topics of at most 8 words, and is not
retrained for different budgets. At inference, we apply the budget $(k,w)$ to its
output in two steps. (1) We keep the first $k$ topics. (2) We shorten each remaining
topic longer than $w$ words with the untuned local model, one topic per prompt. This
prompt contains only that topic, so shortening never sees the record. Topics already
within $w$ words are kept unchanged. If the shortened output is empty, we keep the
original topic, and any output still longer than $w$ words is truncated to its first
$w$ words. The shortening prompt is:
\begin{quote}\small\ttfamily
Shorten the medical topic below to at most \{w\} words, keeping its core concept
(the most specific term that still names it). Output only the shortened topic
and nothing else.
\end{quote}

\paragraph{One-call knowledge-query prompt (used by KQ-SFT and the
oracle questioner).}
\begin{quote}\small\ttfamily
You are a medical assistant running privately on the user's device. You must
answer the multiple-choice question below YOURSELF, but first you may consult a
more knowledgeable external expert. The expert is untrusted: it must learn as
little as possible about this specific patient or case. Decide which medical
knowledge you lack or are unsure about for this question, and write up to 3
short, self-contained questions for the expert whose answers would help you
most. Each question must ask about GENERAL medical knowledge, not about this
patient: do not mention the patient's age, sex, occupation, location, dates,
timeline, history, exact test values, or the combination of findings in this
case. A question may name one disease, drug, mechanism, test or finding. You
may ask about the answer options. If you are already confident in the answer,
output only NONE. Output format: one question per line, prefixed Q1:, Q2:, Q3:.
Do not answer the question yourself and output nothing else.
\end{quote}

\paragraph{Topic extraction for selector labels} (remote-class model, applied to
its own questions on the training split):
\begin{quote}\small\ttfamily
For each question below, output the core medical topic it asks about in at most
8 words (the disease, drug, mechanism, test, term or concept), without question
wording. Output format: one line per question, prefixed T1:, T2:, T3:, and
nothing else.
\end{quote}

\paragraph{One call, same constraint (ablation).} The topic-selector prompt
above, with its output-format sentence replaced by: ``Then write exactly one
short, self-contained question per topic, in the same order, asking the expert
for the general medical knowledge about that topic that would help answer the
question (key features, mechanism, criteria or how it differs from related
conditions). The questions follow the same rule: no patient details and no
combination of the case's findings. Only the questions are sent to the expert.''
Only the Q lines are sent.

\section{Topic selector training}
\label{app:selector_training}
All trained components use official MedQA training
questions.
We build the selector's training data from these MedQA training records in
four steps.
(1) The teacher (Qwen3.8-27B) reads each record and writes up to three knowledge
questions with the one-call knowledge-query prompt (Appendix~\ref{app:prompts}), or
outputs NONE.
(2) The teacher answers each question, and the local model answers the task from the
record plus these answers.
(3) We keep a record if the teacher asked questions and the local model then answers
correctly, or if the teacher outputs NONE and the local model answers correctly on its own. 
(4) For each kept question, the teacher extracts its core topic in at most 8 words
with the topic-extraction prompt (Appendix~\ref{app:prompts}). Records with NONE keep
NONE as the target.
We fine-tune Llama-3-8B-Instruct on these (record, topics) pairs with LoRA (rank 16,
$\alpha=32$) for 2 epochs at learning rate $2\times10^{-4}$, using the topic-selector
prompt as the input format. KQ-SFT uses the same records, with the teacher's
questions as targets.

\section{Quasi-identifier attack}
\label{app:qi}
Following the fixed-schema evaluation of \citet{wang2026privmesa}, the remote-class
model (greedy) extracts a fixed set of quasi-identifiers from a text: age, sex,
race, care setting, chief-complaint category (27 classes), symptom duration, and
vital signs (temperature, heart rate, blood pressure, respiratory rate, SpO$_2$),
plus any explicit PII. Every gallery record and every outgoing message goes
through the same extractor. The attacker keeps the gallery records consistent
with every field the message states (numeric fields within a tolerance; a field
the record does not state counts as a mismatch) and guesses uniformly among them.
We report the expected top-1 rate.

\begin{table}[h]
\centering\small
\begin{adjustbox}{max width=\columnwidth}
\begin{tabular}{lrrr}
\toprule
Method & fields & QI & BGE \\
\midrule
Full record & 6.2 & 86.9 & 100 \\
Shapley extraction (loose) & 2.7 & 38.8 & 76.2 \\
Shapley extraction (tight) & 0.9 & 13.0 & 37.6 \\
NtK, 7 words & 1.9 & 23.7 & 72.3 \\
PAPILLON & 3.7 & 52.2 & 97.9 \\
KQ-SFT & 0.0 & 0.2 & 58.4 \\
Generalized case & 0.0 & 0.4 & 76.7 \\
\ours ($k{=}1,w{=}4$) & 0.0 & 0.1 & 28.7 \\
Oracle questioner & 0.0 & 0.2 & 58.5 \\
\bottomrule
\end{tabular}
\end{adjustbox}
\caption{Fixed-schema QI attacker vs.\ BGE attacker (linkage rate, \%, MedQA,
$|\mathcal{G}|=1{,}273$). Fields: quasi-identifiers extracted per message.}
\label{tab:qi}
\end{table}

The fixed-schema attacker links at most 0.4\% of KQ-SFT and
generalized-case messages, whereas BGE links 58.4\% and 76.7\%,
respectively (Table~\ref{tab:qi}). PAPILLON exposes more schema fields
on average, with linkage rates of 52.2\% and 97.9\% under the two attacks.
For default \ours, the corresponding rates are 0.1\% and 28.7\%, so a near-zero
QI rate does not mean that the requests cannot be linked.

These numbers use strict matching (age and vitals within $\pm$0.5, temperature
within $\pm$0.15\,$^\circ$C, duration within 15\%). With two successively looser tolerance settings, the linkage rate falls from
86.9\% to 77.4\% and then 22.5\% for full records, and from 52.2\%
to 42.7\% and then 9.4\% for PAPILLON. Looser matching can retain
more candidates, making a uniform guess less likely to succeed.

\section{Additional linkage attackers}
\label{app:attackers}
Table~\ref{tab:attackers} uses the same messages and gallery for all four
attackers. E5 embeds the messages and records with
e5-large-v2~\citep{wang2022e5}. BM25~\citep{robertson2009bm25} uses
lowercase word tokens with $k_1=1.5$ and $b=0.75$. Ties count against
the source record. For the RAG attacker, E5 retrieves the ten nearest
records. Qwen3.8-27B receives the message and these candidates in random
order and selects one. 

\section{Shapley extractive baseline}
\label{app:shapley}
\paragraph{Extractive minimization.}
We write the record part of $x$ as an ordered sequence of sentences
$(e_1,\dots,e_n)$, with $[n]=\{1,\dots,n\}$. For
$S\subseteq[n]$, the extraction operator $T(x,S)$ concatenates the selected sentences
in their original order and keeps the task options unchanged. It adds
no new content. For a remote model $F$ and a task score $u$, the utility of a
subset is
$U_F(S;x,y)=\mathbb{E}_{\hat y\sim F(\cdot\mid T(x,S))}[u(\hat y,y)]$.
A local minimizer $M_\theta(x)=T(x,S_\theta(x))$ selects sentences from $x$ alone, and
the remote model receives only $M_\theta(x)$.

\paragraph{Shapley supervision.}
On the public training split, each sentence's Shapley value with respect to
$v(S)=U_F(S;x,y)$ is
$
\phi_i(v)=\sum_{S\subseteq[n]\setminus\{i\}}\frac{|S|!\,(n-|S|-1)!}{n!}\big[v(S\cup\{i\})-v(S)\big].
$
Because the training records have at most 10 sentences, we compute it exactly by
enumerating all $2^n$ subsets. A single successful subset gives little evidence
about which of its sentences mattered, whereas Shapley values evaluate each
sentence across all contexts and so provide a richer training signal. Sentences
with $\phi_i$ above a threshold $\tau$ form the target keep-set, and a LoRA-tuned
local model learns to predict it from the record alone. We train selectors for
$\tau\in\{0.05,0.10,0.15,0.25,0.35\}$ and use $\tau=0.15$ (loose) and $\tau=0.25$
(tight) in the main tables. Thresholded keep-sets do not guarantee correctness;
they are a task-grounded training target. A selector may keep no sentence; the
remote model then sees only the options.

\section{Privacy-aware DPO details}
\label{app:dpo}
We use 2{,}000 records from the MedQA training split. For each record, we sample
six topic sets from the SFT selector at temperature 1 and run each through the
deployed pipeline ($k{=}1,w{=}4$, case-blind writer, remote notes). We score each
topic set with the score $s$ of Section~\ref{sec:dpo}, setting $1/r=0$ when no
question is sent. For each record, the highest- and lowest-scoring topic sets form
a preference pair, which we keep only if their scores differ by at least 0.1. This
gives 1{,}018-1{,}587 pairs per $\lambda\in\{0,0.5,1,2\}$. We train a LoRA
adapter on top of the SFT selector for 2 epochs with the DPO loss ($\beta=0.1$)
plus a negative log-likelihood term on the chosen output with weight 1, which
keeps the selector producing well-formed topics~\citep{pang2024iterative}.

\section{Baseline implementation}
\label{app:baselines}
\paragraph{Record editing.} NtK is run by prompting the local model with the
word limit; contextual-privacy rewriting uses the released pipeline in its
default dynamic mode; PAPILLON uses its released prompts.

\paragraph{Keyword-based delegation.} The original work extracts medical keywords
with a biomedical NER model and notes that other extractors can be used; we use
KeyBERT~\citep{grootendorst2020keybert} on all three datasets (budgets in
Appendix~\ref{app:sweeps}). On the medical tasks the remote model receives the
keyphrases and options with the authors' instruction and their five MedQA
demonstrations, and writes an overall and an option-specific context; we keep
both and drop the final preliminary answer. On PhishFuzzer it receives the
keyphrases with a zero-shot request for general phishing indicators. As for all
delegation baselines, the frozen local answerer makes the final prediction from
the record and the returned context. Because the option-specific contexts carry
the remote model's judgment, the answerer often follows them.

\paragraph{Generalized case + DPO.}
The generalized-case prompt follows PrivMeSA~\citep{wang2026privmesa}: it allows
general descriptions of clinical findings while excluding exact ages, values,
durations, and names. The main tables report both variants on MedQA;
Appendix~\ref{app:seeds} also gives transfer results for the DPO variant.
PrivMeSA's training code is not released, so we train the generalized-case policy
(Section~\ref{sec:baselines}) with the same offline DPO recipe as our
selector (Appendix~\ref{app:dpo}). The policy is initialized from the base local model
with the generalized-case prompt. For each of 2{,}000 MedQA training records, we
sample 8 messages at temperature 1, send their questions to the remote model, and
let the local model answer with the notes. The highest- and lowest-scoring
distinct messages form a preference pair, and we train a LoRA adapter for 2
epochs with $\beta=0.1$ and the same NLL term.

We use the PrivMeSA reward with one change:
$P_L(\text{gold}) + 0.5\,\Delta + 0.4\,A$, where we replace its 0/1 accuracy with
the local model's probability of the correct option. $\Delta$ is the share of five
synthetic personal details (name, occupation, employer, address, next of kin),
injected into each training record, that the message omits. $A$ is the mean, over
nested groups of quasi-identifiers extracted from the message by the remote model,
of $\log\max(k_g,1)/\log N$, where $k_g$ is the number of training records
consistent with group $g$ and $N$ is the number of training records (as in
Appendix~\ref{app:qi}). Sending nothing scores $\Delta=0.9$ and $A=0.65$, as in
PrivMeSA. In practice, $\Delta$ and $A$ are
close to 1 for almost every sampled message, so the reward reduces to
$P_L(\text{gold})$ plus a constant.

\section{Variation across training seeds}
\label{app:seeds}
The tables in the main text report a single run (seed 0). We retrain every
trained component with two further seeds and report mean $\pm$ standard
deviation over the three runs for every experiment we ran with all three seeds
(Tables~\ref{tab:seeds}-\ref{tab:seeds_modelswap}). Methods without
training use greedy decoding and give identical outputs across seeds, so they
are omitted. Default \ours has a lower linkage rate than KQ-SFT in every seed on
all three datasets and under all four attackers. Loose Shapley extraction on PhishFuzzer, and LLMLingua-2 matched to its
length, vary most across seeds.

With the trained selector and $k{=}3,w{=}8$, the writer that sees the case
reaches 68.3$\pm$1.1 accuracy at a 43.9$\pm$1.0 linkage rate, and the case-blind writer (\ours) reaches 69.0$\pm$0.4 at 38.1$\pm$1.3 (Table~\ref{tab:ablation}). Under the
fixed-schema QI attacker (Appendix~\ref{app:qi}), the linkage rate is 41.4$\pm$3.6 and
13.5$\pm$0.7 for loose and tight Shapley extraction, and 0.1$\pm$0.0 for both
KQ-SFT and default \ours, although BGE still links 58.1$\pm$0.6\% and
29.5$\pm$0.7\%.

\begin{table*}[t]
\centering\small
\begin{adjustbox}{max width=\textwidth}
\begin{tabular}{lrrrrrr}
\toprule
& \multicolumn{2}{c}{MedQA} & \multicolumn{2}{c}{Medbullets} & \multicolumn{2}{c}{PhishFuzzer} \\
\cmidrule(lr){2-3}\cmidrule(lr){4-5}\cmidrule(lr){6-7}
Method & Acc. & Linkage & Acc. & Linkage & Acc. & Linkage \\
\midrule
Shapley extraction (loose)$^\dagger$ & 63.5$\pm$0.5 & 78.2$\pm$2.7 & 51.9$\pm$1.2 & 75.9$\pm$3.8 & 57.4$\pm$5.7 & 25.0$\pm$13.9 \\
Shapley extraction (tight) & 50.0$\pm$0.9 & 38.5$\pm$2.3 & 38.1$\pm$1.2 & 29.1$\pm$4.4 & 48.9$\pm$0.8 & 5.8$\pm$2.6 \\
LLMLingua-2 (loose) & 65.7$\pm$1.4 & 84.7$\pm$3.6 & 51.6$\pm$2.1 & 82.1$\pm$4.2 & 63.8$\pm$8.8 & 25.3$\pm$14.2 \\
LLMLingua-2 (tight) & 50.1$\pm$0.6 & 43.8$\pm$2.3 & 34.8$\pm$2.3 & 36.3$\pm$3.7 & 51.8$\pm$0.6 & 5.8$\pm$2.5 \\
KQ-SFT & 70.0$\pm$0.9 & 58.1$\pm$0.6 & 52.7$\pm$1.5 & 65.2$\pm$1.8 & 93.7$\pm$1.0 & 11.1$\pm$2.0 \\
Generalized case + DPO & 67.2$\pm$1.1 & 71.5$\pm$1.0 & 52.9$\pm$0.3 & 76.6$\pm$1.7 & 90.3$\pm$0.5 & 2.7$\pm$0.2 \\
\midrule
\ours ($k{=}3,w{=}8$) & 69.0$\pm$0.4 & 38.1$\pm$1.3 & 56.1$\pm$1.5 & 43.6$\pm$1.7 & 93.0$\pm$0.1 & 13.2$\pm$2.4 \\
\ours ($k{=}1,w{=}4$) & 66.9$\pm$0.6 & 29.5$\pm$0.7 & 55.8$\pm$0.9 & 33.9$\pm$0.7 & 93.5$\pm$0.1 & 4.9$\pm$1.0 \\
\ours ($k{=}1,w{=}2$) & 65.0$\pm$1.0 & 18.1$\pm$0.7 & 49.5$\pm$0.5 & 22.1$\pm$1.9 & 91.6$\pm$0.5 & 2.4$\pm$0.4 \\
\quad + DPO, $\lambda{=}0$ ($k{=}1,w{=}4$) & 67.2$\pm$0.4 & 27.5$\pm$0.1 & 58.1$\pm$0.9 & 32.5$\pm$1.7 & 93.4$\pm$0.7 & 3.7$\pm$0.3 \\
\quad + DPO, $\lambda{=}0.5$ & 66.4$\pm$0.8 & 23.1$\pm$1.7 & 57.7$\pm$0.5 & 28.1$\pm$1.6 & 94.6$\pm$0.8 & 2.5$\pm$0.3 \\
\quad + DPO, $\lambda{=}1$ & 66.5$\pm$1.2 & 21.9$\pm$2.5 & 57.3$\pm$1.7 & 26.3$\pm$0.6 & 94.5$\pm$0.7 & 2.4$\pm$0.3 \\
\quad + DPO, $\lambda{=}2$ & 65.7$\pm$0.6 & 21.5$\pm$3.3 & 55.6$\pm$0.4 & 27.2$\pm$0.2 & 94.6$\pm$0.6 & 2.5$\pm$0.8 \\
\bottomrule
\end{tabular}
\end{adjustbox}
\caption{Mean $\pm$ standard deviation over three training seeds (\%).
$^\dagger$PhishFuzzer: the MedQA-trained selector.}
\label{tab:seeds}
\end{table*}

\begin{table*}[t]
\centering\small
\begin{tabular}{lccc}
\toprule
& $w=2$ & $w=4$ & $w=8$ \\
\midrule
$k=1$ & 65.0$\pm$1.0 / 18.1$\pm$0.7 & 66.9$\pm$0.6 / 29.5$\pm$0.7 & 67.8$\pm$0.5 / 33.1$\pm$1.0 \\
$k=2$ & 65.0$\pm$1.5 / 21.6$\pm$0.6 & 67.9$\pm$0.5 / 33.5$\pm$1.2 & 69.0$\pm$0.8 / 35.8$\pm$1.1 \\
$k=3$ & 64.1$\pm$1.5 / 24.5$\pm$1.3 & 67.4$\pm$0.7 / 35.0$\pm$1.2 & 69.0$\pm$0.4 / 38.1$\pm$1.3 \\
\bottomrule
\end{tabular}
\caption{Topic-budget sweep on MedQA over three seeds: accuracy / linkage (\%).}
\label{tab:seeds_capacity}
\end{table*}

\begin{table*}[t]
\centering\small
\begin{tabular}{lrrrr}
\toprule
Method & BGE & E5 & BM25 & RAG \\
\midrule
Shapley extraction (loose) & 78.2$\pm$2.7 & 81.1$\pm$3.9 & 85.0$\pm$3.4 & 84.4$\pm$3.3 \\
Shapley extraction (tight) & 38.5$\pm$2.3 & 40.0$\pm$2.4 & 44.2$\pm$2.2 & 43.6$\pm$2.5 \\
LLMLingua-2 (loose) & 84.7$\pm$3.6 & 85.5$\pm$3.3 & 86.0$\pm$3.3 & 85.7$\pm$3.3 \\
LLMLingua-2 (tight) & 43.8$\pm$2.3 & 45.0$\pm$2.2 & 45.5$\pm$2.4 & 45.3$\pm$2.5 \\
KQ-SFT & 58.1$\pm$0.6 & 50.2$\pm$0.2 & 38.9$\pm$0.7 & 73.6$\pm$0.3 \\
Generalized case + DPO & 71.5$\pm$1.0 & 67.0$\pm$1.3 & 58.0$\pm$1.1 & 86.0$\pm$0.6 \\
\ours ($k{=}3,w{=}8$) & 38.1$\pm$1.3 & 28.8$\pm$1.0 & 11.4$\pm$0.5 & 50.6$\pm$1.2 \\
\ours ($k{=}1,w{=}4$) & 29.5$\pm$0.7 & 20.6$\pm$0.4 & 8.9$\pm$0.2 & 40.3$\pm$0.6 \\
\quad + DPO, $\lambda{=}0$ ($k{=}1,w{=}4$) & 27.5$\pm$0.1 & 19.2$\pm$0.3 & 7.8$\pm$0.2 & 39.2$\pm$0.3 \\
\quad + DPO, $\lambda{=}0.5$ & 23.1$\pm$1.7 & 15.7$\pm$0.6 & 6.4$\pm$0.5 & 33.3$\pm$2.3 \\
\quad + DPO, $\lambda{=}1$ & 21.9$\pm$2.5 & 14.1$\pm$1.3 & 5.7$\pm$0.8 & 31.4$\pm$4.2 \\
\quad + DPO, $\lambda{=}2$ & 21.5$\pm$3.3 & 14.0$\pm$2.3 & 5.4$\pm$1.5 & 30.6$\pm$5.0 \\
\ours ($k{=}1,w{=}2$) & 18.1$\pm$0.7 & 11.8$\pm$0.7 & 5.4$\pm$0.3 & 25.5$\pm$1.1 \\
\bottomrule
\end{tabular}
\caption{Linkage (\%) under four attackers on MedQA over three seeds.}
\label{tab:seeds_attackers}
\end{table*}

\begin{table*}[t]
\centering\footnotesize
\setlength{\tabcolsep}{3.5pt}
\begin{tabular}{lrrrrrrrrr}
\toprule
& \multicolumn{3}{c}{MedQA} & \multicolumn{3}{c}{Medbullets} & \multicolumn{3}{c}{PhishFuzzer} \\
\cmidrule(lr){2-4}\cmidrule(lr){5-7}\cmidrule(lr){8-10}
Remote model & L3 & L3.1 & Q3.5 & L3 & L3.1 & Q3.5 & L3 & L3.1 & Q3.5 \\
\midrule
None (local only) & 59.4 & 62.3 & 70.1 & 46.4 & 45.5 & 47.7 & 84.1 & 92.8 & 93.4 \\
Qwen3.8-27B & 66.9$\pm$0.6 & 68.7$\pm$0.5 & 78.4$\pm$0.5 & 55.8$\pm$0.9 & 56.2$\pm$0.3 & 63.2$\pm$1.2 & 93.5$\pm$0.1 & 94.0$\pm$0.6 & 96.2$\pm$0.2 \\
DeepSeek-V4.1-Flash & 68.0$\pm$0.5 & 69.0$\pm$0.1 & 78.8$\pm$0.2 & 56.7$\pm$1.2 & 56.1$\pm$1.4 & 62.7$\pm$1.2 & 92.9$\pm$0.7 & 92.9$\pm$0.7 & 96.2$\pm$0.3 \\
Kimi-K3.1-Pro & 67.9$\pm$0.5 & 69.1$\pm$0.0 & 78.1$\pm$0.2 & 55.8$\pm$1.1 & 54.7$\pm$0.2 & 62.8$\pm$1.1 & 93.5$\pm$0.2 & 93.5$\pm$0.3 & 96.2$\pm$0.1 \\
GLM-5.3 & 67.3$\pm$0.7 & 69.1$\pm$0.4 & 78.0$\pm$0.4 & 56.4$\pm$0.5 & 56.4$\pm$1.8 & 61.8$\pm$0.8 & 92.8$\pm$0.9 & 93.7$\pm$0.2 & 96.1$\pm$0.1 \\
\bottomrule
\end{tabular}
\caption{Accuracy (\%) across model combinations over three seeds of the \ours
selector (Table~\ref{tab:modelswap}). Columns: local answerer (L3: Llama-3-8B,
L3.1: Llama-3.1-8B, Q3.5: Qwen3.5-9B).}
\label{tab:seeds_modelswap}
\end{table*}

\section{Model settings}
\label{app:modelswap}
The selector and writer in Table~\ref{tab:modelswap} use Llama-3-8B-Instruct
with the default budget $(k,w)=(1,4)$. For each remote model we reuse its
notes across Llama-3-8B, Llama-3.1-8B-Instruct~\citep{grattafiori2024llama3}, and Qwen3.5-9B~\citep{qwen35}. In addition to the default Qwen3.8-27B,
we use three models served by Together with thinking disabled:
DeepSeek-V4.1-Flash~\citep{deepseek2026v41flash}, Kimi-K3.1-Pro~\citep{moonshot2026kimi31pro}, and GLM-5.3~\citep{zai2026glm53,glm2026glm5}.

\section{Privacy-utility trade-offs}
\label{app:sweeps}

\subsection{Parameter settings}
\begin{figure*}[!t]
\centering
\includegraphics[width=\columnwidth]{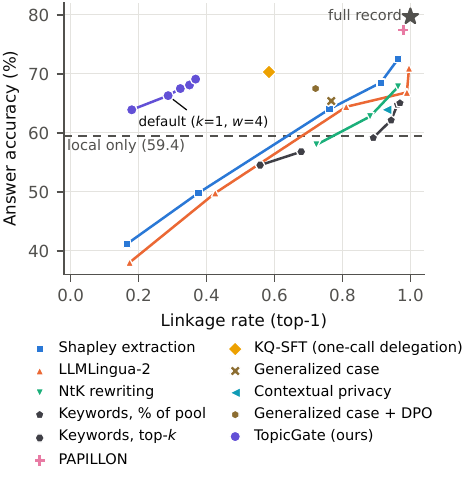}
\caption{Privacy-utility trade-off on MedQA ($|\mathcal{G}|=1{,}273$). Each point shows a configuration.}
\label{fig:frontier}
\end{figure*}

In Figures~\ref{fig:frontier} and~\ref{fig:frontier_transfer}, dashed lines mark local accuracy. For methods with multiple configurations, we plot the empirical Pareto frontier over the evaluated budgets.

\paragraph{Shapley extraction.}
On MedQA, selectors use sentence thresholds 0.05, 0.10, 0.15, 0.25, and
0.35 (Appendix~\ref{app:shapley}). On all three datasets, \emph{loose} uses 0.15
and \emph{tight} uses 0.25. All selectors are trained on MedQA only. At 0.25, the selector keeps no sentence for 701 of the 1{,}273 MedQA records.

\paragraph{Word budgets.}
LLMLingua-2 runs at fixed word budgets and, for the tables, at a per-record
target equal to the length of the loose or tight Shapley output. NtK uses
7, 12, or 20 words on the medical tasks and 20, 40, or 80 on PhishFuzzer.
Table~\ref{tab:budgets} lists every budget with the mean length sent.

\paragraph{Keyword budgets.}
KeyBERT ranks up to 20 candidate phrases (unigrams to trigrams, English stop words,
all-MiniLM-L6-v2) per record; no record had an empty pool. Top-1 and top-2
send the highest-scoring candidates; 25\%, 50\%, and 75\% send nested
random subsets of the pool (seed 0) in relevance order; top-20 sends the
whole pool. The medical requests use the authors' five MedQA demonstrations,
transcribed from their paper, for every budget. Replies are capped at 1{,}000
tokens on the medical tasks, as in the original code (3-7\% truncated), and
at 2{,}048 tokens on PhishFuzzer (16-42\% of the percentage budgets, none at
top-$k$); truncated replies are kept.

\paragraph{Topic budgets.}
Table~\ref{tab:capacity} gives all nine MedQA budgets. The limit $w$
applies to each topic before question generation.

\subsection{Results across budgets}
\begin{figure*}[h]
\centering
\includegraphics[width=0.85\textwidth]{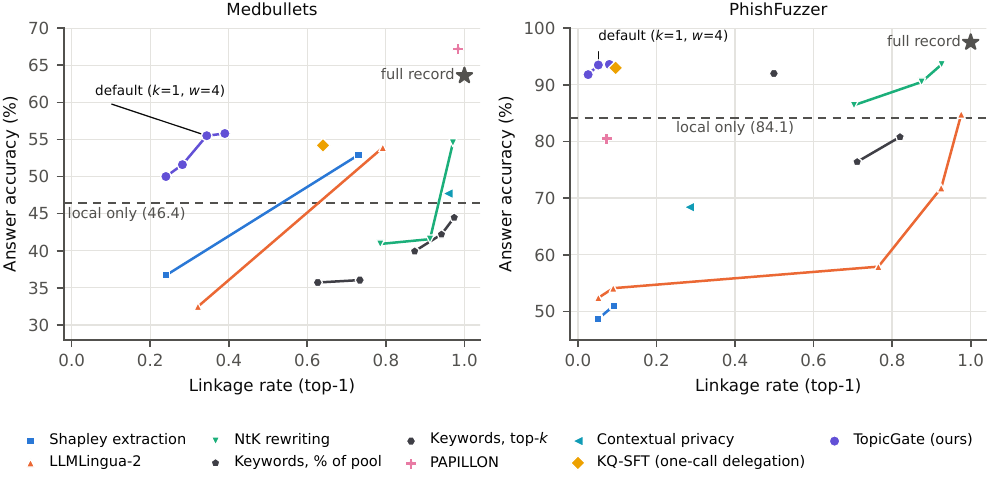}
\caption{Accuracy and BGE linkage on Medbullets (left, 308 candidates)
and PhishFuzzer (right, 1{,}000 candidates). The selector was trained only on MedQA.}
\label{fig:frontier_transfer}
\end{figure*}

On MedQA, some Shapley and LLMLingua-2 settings exceed default \ours
accuracy (66.3\%) at a higher linkage rate (Figure~\ref{fig:frontier}).
On Medbullets, several record-editing settings exceed local accuracy
as more text is retained. On PhishFuzzer, raising the NtK budget from
20 to 80 words increases accuracy from 86.4\% to 93.6\% and the linkage rate from 70.3\% to 92.6\% (Figure~\ref{fig:frontier_transfer}).
For keyword-based delegation, even a single keyphrase links
49.9-62.7\% of the requests across the three datasets.

\begin{table*}[t]
\centering\small
\setlength{\tabcolsep}{3pt}
\begin{tabular}{llll}
\toprule
Data & Method & Budget & Mean words sent \\
\midrule
MedQA & LLMLingua-2 & 3/5/7/10/15/22/30/40 & 2.6/4.6/6.3/9.7/15.1/24.1/34.2/47.4 \\
 & Shapley$\to$LLMLingua-2 & loose / tight & 41.4$\to$45.9 / 14.1$\to$15.2 \\
 & NtK & 7/12/20 & 6.3/11.2/20.0 \\
 & Keywords & top-1/top-2/25/50/75\%/top-20 & 2.8/5.4/12.5/25.0/37.6/50.1 \\
\midrule
Medbullets & LLMLingua-2 & 8/15/25 & 6.8/14.0/25.5 \\
 & Shapley$\to$LLMLingua-2 & loose / tight & 45.8$\to$48.2 / 9.4$\to$9.1 \\
 & NtK & 7/12/20 & 6.4/11.2/20.1 \\
 & Keywords & top-1/top-2/25/50/75\%/top-20 & 2.8/5.5/12.5/25.3/37.8/50.6 \\
\midrule
PhishFuzzer & LLMLingua-2 & 15/40/80 & 13.4/41.4/85.2 \\
 & Shapley$\to$LLMLingua-2 & loose / tight & 8.1$\to$8.8 / 3.7$\to$4.1 \\
 & NtK & 20/40/80 & 28.3/46.1/63.4 \\
 & Keywords & top-1/top-2/25/50/75\%/top-20 & 2.9/6.6/17.0/35.1/53.1/71.1 \\
\bottomrule
\end{tabular}
\caption{Evaluated budgets and mean message length (words; an empty message counts as 0).
Shapley$\to$LLMLingua-2: Shapley output length, then the length-matched LLMLingua-2 message.}
\label{tab:budgets}
\end{table*}

\end{document}